\documentclass[11pt,a4paper]{article}
\usepackage[margin=2.4cm]{geometry}
\usepackage{amsmath,amssymb,bm}
\usepackage{graphicx}
\usepackage[numbers,super,sort&compress]{natbib}
\usepackage[font=small,labelfont=bf,labelsep=period]{caption}
\usepackage{lineno}
\usepackage{setspace}
\usepackage{xr}
\newcommand{\vS}{\mathbf S}
\newcommand{\vL}{\mathbf L}
\newcommand{\vJ}{\mathbf J}
\newcommand{\vB}{\mathbf B}

\newcommand{\so}{\mathrm{SO}}
\newcommand{\ion}{\mathrm{ion}}
\newcommand{\gc}{\mathrm{gc}}
\newcommand{\orb}{\mathrm{orb}}

\begin{document}
\sloppy

\begin{center}
{\LARGE\bfseries Orbital relaxation sets the regimes of Gilbert damping\par}
\vspace{10pt}
{\large Samir Lounis\par}
\vspace{4pt}
{\small Institute of Physics and Halle-Berlin-Regensburg Cluster of Excellence CCE, Martin Luther University Halle-Wittenberg, 06120 Halle (Saale), Germany\\ e-mail: samir.lounis@physik.uni-halle.de\par}
\end{center}

\begin{abstract}
\noindent Gilbert damping sets the energy dissipation of a precessing magnetization, and thereby the switching currents of magnetic memories, the reach of spin waves and the speed of spintronic devices. Since Kambersk\'y, it is traced to the spin--orbit torque, and its change from conductivity-like to resistivity-like behaviour with disorder to the spin--orbit splittings of the bands. Here, we show that for its spin-conserving orbital channel these regimes are set by the actor in between, the atom-centred orbital moment. From angular-momentum conservation, we relate this channel to the moment's relaxation; its static response sets the $g$-shift and anisotropy, and its relaxation time the inertia. A conserving calculation shows that this channel inherits the Elliott--Yafet-like and D'yakonov--Perel'-like regimes of orbital relaxation, and that the crystal field, not the spin--orbit interaction, decides where they meet. This makes the crystal field and orbital-flip scattering knobs for magnetic dissipation, and the damping a probe of orbital relaxation.
\end{abstract}

\section*{Introduction}

Relaxation processes control how fast a magnetization driven out of equilibrium returns to its ground state, and with it the speed and energy consumption of magnetic devices. The damping fixes the current needed to switch a spin-transfer-torque memory~\cite{Slonczewski1996,Sun2000}, the distance over which spin waves carry information in magnonic circuits~\cite{Chumak2015}, and, together with the magnetic inertia, the response of magnets at terahertz frequencies~\cite{Neeraj2021}. Some applications call for ultralow damping, others for fast relaxation, and engineering either requires knowing which microscopic scale controls it. In most descriptions of magnetization dynamics, they enter through the Landau--Lifshitz--Gilbert (LLG) equation~\cite{Gilbert2004},
\begin{equation}\label{eq:LLG}
\frac{d\hat{\mathbf m}}{dt}=-\gamma\,\hat{\mathbf m}\times\vB+\alpha\,\hat{\mathbf m}\times\frac{d\hat{\mathbf m}}{dt},
\end{equation}
where $\hat{\mathbf m}$ is the direction of the magnetization, $\gamma$ the gyromagnetic ratio, $\vB$ the effective magnetic field and $\alpha$ the Gilbert damping parameter. In itinerant ferromagnets, the microscopic origin of $\alpha$ was identified by Kambersk\'y: the spin--orbit interaction (SOI) exerts a torque on the electron spin, and $\alpha$ is given by the low-frequency limit of the correlation function of that torque~\cite{Kambersky1976,Kambersky2007}. As function of the electronic lifetime, the damping displays two regimes. In clean samples it grows with the lifetime, similarly to a conductivity, while in dirty samples it grows with disorder, similarly to a resistivity. The competition between the two explains the non-monotonic temperature dependence of the damping of Fe, Co and Ni~\cite{Gilmore2007,Khodadadi2020}. In the standard picture, both regimes follow from the band structure: intraband transitions dominate as long as the broadening is smaller than the spacing of the bands connected by the torque, and interband transitions take over once it is larger~\cite{Gilmore2007}. The crossover is then set by the SOI splittings.

In recent years, the orbital angular momentum has become a central player in this context. It is efficiently generated in light metals~\cite{Go2018}, exerts torques on magnets~\cite{GoLee2020}, and is pumped by a precessing magnetization~\cite{Go2025,Pezo2024,Ren2025,Hayashi2024}. For the damping itself, first-principles calculations trace the damping of Fe below room temperature to intraband orbital excitations in the $\Delta_5^\uparrow$ bands, a picture confirmed by quantum oscillations of $\alpha$ in Fe(001) films~\cite{Chen2025}. In two-dimensional van der Waals ferromagnets, mirror symmetry forbids these intraband transitions and removes the conductivity-like damping~\cite{Chen2025vdW}, while a minimal $p$-orbital model relates $\alpha$ to a phenomenological orbital relaxation rate~\cite{LeeKimLee2026}. The relaxation of orbital angular momentum itself exhibits two regimes: in clean metals the orbital moment relaxes at the rate of momentum scattering, similarly to the Elliott--Yafet mechanism, while in dirty ones scattering averages out the crystal field and protects the orbital moment, similarly to the D'yakonov--Perel' mechanism~\cite{Manchon2026,Sohn2024}. The associated time scale is, however, debated. Kinetic theory predicts femtoseconds, whereas Hanle and pumping experiments report picoseconds~\cite{Sala2023,Sun2025,Kang2026}, and recent calculations and experiments indicate that the orbital polarization in metals is rather local~\cite{RangKelly2026,Valet2025PRL,Yactayo2026}.

These developments raise a simple question. If the damping proceeds through the orbital moment, are the two regimes identified by Kambersk\'y the two regimes of orbital relaxation? And if so, what sets the crossover between them, the SOI or the crystal field? For the spin of conduction electrons, analogous mappings were established~\cite{Tserkovnyak2004,Sokolewicz2024}. For the orbital moment, the crossover would rather be set by the crystal field, which locks the orbital character of the Bloch states to their direction of motion. Answering the question requires, however, a conserving treatment of disorder, since vertex corrections are known to be essential for the damping~\cite{GarateMacDonald2009,Ebert2011,Mankovsky2013,Turek2015} and, more generally, for transport and for the response of multiband systems~\cite{Mertig1999,ValetRaimondi2025}. Existing works either compute the damping with a constant broadening~\cite{Chen2025}, describe orbital relaxation by a phenomenological rate~\cite{LeeKimLee2026} (see Supplementary Note 12 for a comparison), or establish the two regimes of orbital relaxation without addressing the damping~\cite{Manchon2026}. How these regimes are transferred into the Gilbert damping of an itinerant ferromagnet has therefore not been established.

In this work, we establish this transfer. Starting from the equations of motion of the spin, orbital and total angular momenta, we show that the magnetization dynamics is naturally formulated as two coupled problems, one for the spin and one for the orbital moment. Closing the orbital problem in the limit of strong exchange, we relate the spin-conserving part of the damping to the dissipative response of the atom-centred orbital moment, and obtain along the way the spectroscopic $g$-shift, the magnetocrystalline anisotropy and the magnetic inertia. We then evaluate the damping and the orbital relaxation on the same footing in a model of $t_{2g}$ bands, with a self-energy and vertex corrections that satisfy the Ward identities of the disorder problem. In this model, the orbital channel of the damping inherits both regimes of orbital relaxation, and the crossover follows the crystal-field splitting at the Fermi surface, while the SOI only sets the size of the damping. The resistivity-like branch of this channel exists only with vertex corrections and reflects the motional narrowing of a single orbital dipole mode; orbital-flip scatterers suppress it. Two regimes of orbital relaxation do not, however, necessarily produce a minimum of the total damping, since the spin-flip channel can compensate the rise of the orbital one.

\section*{Results}

\subsection*{Angular-momentum balance}

We consider electrons in a crystal with clamped ions, described by $H = H_{\rm kin} + V_{\ion} + H_{ee} + H_{\so} + \mu_B\vB\cdot(\vL+2\vS)$, where $\vS$ is the total spin and $\vL$ the total orbital angular momentum (both in units of $\hbar$), $H_{ee}$ the Coulomb repulsion between electrons, and $H_\so=\sum_{i,I}\xi_I(|\mathbf r_i-\mathbf R_I|)\,\vL_{iI}\cdot\mathbf s_i$ the SOI of electron $i$ in the potential of ion $I$, written with the orbital angular momentum $\vL_{iI}$ about that ion. Two features of $H_\so$ will be important throughout: it is a one-body operator, such that the spin of each electron couples to its own orbital moment, and it is concentrated near the nuclei, such that only the atom-centred orbital moment enters it. Unless stated otherwise, ``orbital moment'' refers below to this atom-centred moment.

Since the kinetic energy, the ionic potential and the Coulomb repulsion commute with $\vS$, only the SOI and the magnetic field can modify the spin:
\begin{equation}\label{eq:Sdot}
\dot\vS = \frac{2\mu_B}{\hbar}\,\vB\times\vS + \frac{1}{\hbar}\sum_{i,I}\xi_I\,\vL_{iI}\times\mathbf s_i .
\end{equation}
Without SOI, the total spin is conserved apart from its precession in the field, and the uniform precession has a single undamped pole at the Larmor frequency, independently of the exchange splitting or of electronic correlations. The orbital moment obeys a similar equation, which contains, in addition, the torque of the ionic potential. Adding both, the total angular momentum $\vJ=\vL+\vS$ evolves as
\begin{equation}\label{eq:Jdot}
\dot\vJ = \frac{i}{\hbar}\big[V_\ion+H_\so,\,\vJ\big] + \frac{\mu_B}{\hbar}\,\vB\times(\vL+2\vS),
\end{equation}
where, without SOI, the first term reduces to the lattice torque $-\hbar^{-1}\sum_i\mathbf r_i\times\nabla_iV_\ion$ acting on the orbital motion only (a small lever-arm correction is discussed in Supplementary Note 1).

\begin{figure}[t]
\centering
\includegraphics[width=\textwidth]{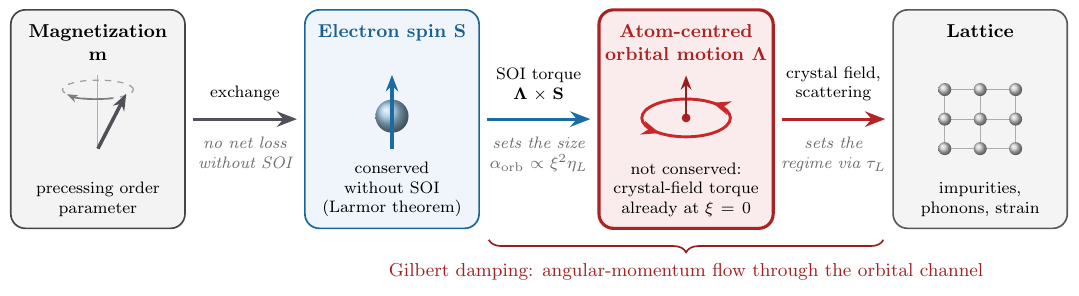}
\caption{\textbf{Route of the angular momentum from a precessing magnetization to the lattice in a bulk ferromagnet.} Exchange transfers it from the magnetization to the electron spin without loss. The spin can pass it on only through the SOI torque, whose orbital factor is the SOI-weighted atom-centred operator $\bm\Lambda$ [Eq.~\eqref{eq:Sdot}]; this step sets the size of the damping. The orbital motion is not conserved even without SOI and hands the angular momentum to the lattice through the crystal field and scattering; this step, through the orbital relaxation time $\tau_L$, sets the regime of the orbital channel of the damping.}
\label{fig:chain}
\end{figure}

Equations~\eqref{eq:Sdot} and \eqref{eq:Jdot} define the route of the angular momentum, illustrated in Fig.~\ref{fig:chain}. The SOI transfers angular momentum between the spin and the orbital moment, but does not change $\vJ$; the field acts on $\vL+2\vS$ and not on $\vJ$, which is at the origin of the $g$-shift; and only the crystal field takes angular momentum out of the electrons, acting on the orbital motion only. In a bulk magnet, the precessing magnetization therefore transfers its angular momentum to the electron spin, which can pass it on only through the SOI to the atom-centred orbital motion, which hands it to the lattice via the crystal field. The dynamics of $\vJ$ alone does not close, and the magnetization dynamics is naturally formulated as two coupled problems, one for the spin and one for the orbital moment.

\subsection*{Gilbert damping and its orbital channel}

We start with the first problem. Applying twice the equation-of-motion identity $\omega\chi_{AB}=-\langle[A,B]\rangle+i\chi_{\dot AB}$ to the transverse spin susceptibility, with $\dot S^-$ given by Eq.~\eqref{eq:Sdot}, gives an exact relation between the spin and torque correlators (Supplementary Note 2). Comparing it with the transverse response of the LLG equation~\eqref{eq:LLG}, we obtain Kambersk\'y's torque-correlation formula~\cite{Kambersky2007,Hankiewicz2007},
\begin{equation}\label{eq:alpha}
\alpha = -\frac{\eta_{T^+T^-}}{2\langle S_z\rangle},
\end{equation}
where $T^\pm=T_x\pm iT_y$ are the components of the SOI torque of Eq.~\eqref{eq:Sdot}, $\eta_{AB}$ is the low-frequency slope of the absorptive part of $\chi_{AB}$ (Methods), and $\langle S_z\rangle<0$ for a magnetization along $+z$, so that $\alpha>0$. The relation is exact for any exchange splitting; its interpretation through a Gilbert parameter assumes that the transverse response is dominated by a weakly damped precession mode, $\alpha\ll1$. The same result follows for interacting electrons within time-dependent density-functional theory (Supplementary Note 2).

The difficulty lies entirely in the orbital content of the torque correlator. The torque is a one-body operator, a sum over electrons of $\bm\lambda_i\times\mathbf s_i$ with $\bm\lambda_i=\sum_I\xi_I\vL_{iI}$, and its components split into two parts,
\begin{equation}\label{eq:torque}
T^+ = -i\left(\Lambda^+S_z - \Lambda_zS^+\right),\qquad \Lambda^+S_z\equiv\sum_i\lambda^+_i s_{z,i},\quad \Lambda_zS^+\equiv\sum_i\lambda_{z,i}s^+_i .
\end{equation}
The first part modifies the orbital state while conserving the spin projection, whereas the second one flips the spin. The same split underlies the band-resolved analysis of Fe in Ref.~\cite{Chen2025}, where the $\Delta_5^\uparrow$ states contribute through the first term. Once inserted in Eq.~\eqref{eq:alpha}, the split provides an orbital channel, a spin-flip channel and their interference,
\begin{equation}\label{eq:channels}
\alpha_\orb = -\frac{\eta_{\Lambda^+S_z;\,\Lambda^-S_z}}{2\langle S_z\rangle}, \qquad
\alpha_{\rm flip} = -\frac{\eta_{\Lambda_zS^+;\,\Lambda_zS^-}}{2\langle S_z\rangle},
\end{equation}
with $\alpha=\alpha_\orb+\alpha_{\rm flip}+\alpha_{\rm mix}$. While the first two channels are positive, the interference term can have either sign. The decomposition is an exact bookkeeping identity and should not be interpreted as three independent dissipation processes. Conductivity-like damping requires intraband matrix elements of the torque, which have two possible sources: an orbital texture within one spin channel, as for the $\Delta_5^\uparrow$ bands of Fe~\cite{Chen2025}, collected by the orbital channel, or SOI-induced spin textures where majority and minority bands hybridize~\cite{Valet2026}, collected by the spin-flip and interference channels.

\subsection*{Eliminating the orbital moment}

We now turn to the second problem. Its closure requires an approximation, and we consider the limit in which the exchange splitting $\Delta$ is large compared with the SOI constant $\xi$ of a single shell and with the relevant frequencies. Every electronic state then carries a definite spin projection $\sigma=\pm1$ along the spin direction $-\hat{\mathbf m}$, and an electron of block $\sigma$ has spin $\mathbf s_i=-(\sigma/2)\hat{\mathbf m}$. Inserting it into the torque of Eq.~\eqref{eq:Sdot} gives $\sum_i\xi\vL_i\times\mathbf s_i=-\xi\,\bm{\mathcal M}\times\hat{\mathbf m}$, with the spin-weighted orbital moment
\begin{equation}\label{eq:Mspin}
\bm{\mathcal M}=\sum_\sigma\frac{\sigma}{2}\,\bm\ell_\sigma ,
\end{equation}
where $\bm\ell_\sigma$ is the atom-centred orbital moment of block $\sigma$. The spin feels $\bm{\mathcal M}$ rather than the total orbital moment, since each electron's spin couples to its own orbital moment. The orbital moment of each block is, in turn, driven by two fields: the SOI field $\mathbf h^{\rm SO}_\sigma=\xi(\sigma/2)\hat{\mathbf m}$, of opposite signs for the two blocks, and the orbital Zeeman field $-\mu_B\vB$, the same for both. Since the SOI is concentrated near the nuclei, only the atom-centred orbital moment enters the former, while the moment $\vL_\gc$ that couples to a uniform field also contains itinerant circulation, described by the modern theory of orbital magnetization~\cite{Thonhauser2005,Lopez2012,Ahuja2026}. Eliminating the orbital moment through its linear response and expanding at low frequency (Supplementary Note 3), the spin equation takes the form of the LLG equation, with coefficients that follow order by order in frequency.

At zeroth order, we obtain the precession frequency $\omega_r=g\mu_BB_0+\omega_K$, with the $g$-shift and the anisotropy frequency
\begin{equation}\label{eq:dg}
\Delta g=-\frac{\xi}{|\langle S_z\rangle|}\sum_\sigma\frac{\sigma}{2}\,\chi^{\sigma}_{L_zL_{\gc,z}}(0),\qquad
\omega_K=\frac{\xi^2}{4|\langle S_z\rangle|}\sum_\sigma\Big[\chi^\sigma_{L_zL_z}(0)-\chi^\sigma_{L_xL_x}(0)\Big],
\end{equation}
where $\chi^\sigma$ denotes the response of the atom-centred orbital moment of block $\sigma$. These are classic results in a common form, which provides a consistency check of the framework: they reduce to the Van Vleck result for a single electron, to Kittel's relation $g-2=2\mu_L/\mu_S$~\cite{Kittel1949} when the mixed and local susceptibilities coincide, and to Bruno's relation between magnetocrystalline anisotropy and orbital-moment anisotropy~\cite{Bruno1989}.

At first order in frequency, the slope of the orbital response produces the Gilbert term. Defining the transverse orbital damping $\eta_L \equiv \sum_\sigma\big(\eta^{\sigma}_{L_xL_x}+\eta^{\sigma}_{L_yL_y}\big)$, i.e. the dissipative coefficient of the atom-centred orbital moment in response to a transverse orbital field, we obtain
\begin{equation}\label{eq:alphaorb}
\alpha_\orb \simeq \frac{\xi^2\,\eta_L}{8|\langle S_z\rangle|}.
\end{equation}
Equation~\eqref{eq:alphaorb} is the central relation of this work. Valid to leading order in $\xi/\Delta$, it states that the spin-conserving part of the Gilbert damping is given by the dissipative transverse response of the atom-centred orbital moment, weighted by $\xi^2$. The same result follows directly from the orbital channel of Eq.~\eqref{eq:channels}, and in the model below it is accurate within 3\% for $\xi/\Delta\lesssim0.17$ (Supplementary Note 9). Physically, the precessing spin drags, through the SOI, the orbital moment of each block; the orbital moment lags behind, and the lagging moment exerts back on the spin a torque proportional to $\dot{\hat{\mathbf m}}$. At second order, the expansion produces an inertial term $-\beta\,\hat{\mathbf m}\times\ddot{\hat{\mathbf m}}$; for a single orbital relaxation time $\tau_L$, defined below, $\beta=\alpha_\orb\tau_L$, i.e. the inertial time of the magnetization is the orbital relaxation time. Unquenched orbital angular momentum was recently proposed as the origin of spin inertia within a two-sublattice model~\cite{Basu2026}; the present result relates the inertia of quenched moments to the relaxation of the itinerant orbital response.

\subsection*{Orbital relaxation time}

Equation~\eqref{eq:alphaorb} transfers the problem from the spin to the orbital moment. The two conservation laws lead to a very different behaviour for the two. Since the spin is nearly conserved, its spectral weight accumulates in a sharp resonance, whose width defines the damping. In contrast, the orbital moment is not conserved even without SOI: the weight of a Larmor-like pole nearly vanishes for a quenched orbital moment, while the crystal-field torque is of the order of the crystal-field splitting. The spectral weight of the transverse orbital response therefore lies at the crystal-field transition energies and in an intraband relaxational peak centred at zero frequency, and at ferromagnetic-resonance frequencies only its low-frequency slope $\eta_L$ enters the damping (Supplementary Note 4).

The static orbital response consists of an intraband part, carried by the distribution of electrons at the Fermi surface, and an interband part, carried by coherences between bands (Methods). Only the former relaxes, since the latter follows the field without delay~\cite{ValetRaimondi2025}. We therefore define the orbital relaxation time as $\tau_L \equiv \eta_L/\chi^{\rm intra}_L$, which is exact as a definition and acquires a transparent meaning when a single relaxation time dominates, since the intraband response then takes the Debye form $\chi^{\rm intra}_L/(1-i\omega\tau_L)$. Inserted in Eq.~\eqref{eq:alphaorb}, it gives
\begin{equation}\label{eq:alphatau}
\alpha_\orb \simeq \frac{\xi^2\,\chi^{\rm intra}_L\,\tau_L}{8|\langle S_z\rangle|}.
\end{equation}
The orbital channel of the Gilbert damping is thus the product of a static quantity, the intraband orbital susceptibility, and a dynamical one, the orbital relaxation time. Whenever the former varies slowly, the damping follows the latter.

The orbital relaxation time is controlled by the crystal field, which locks the orbital character of a Bloch state to its direction of motion. The torque exerted by the crystal field on $\vL$ is itself a multipole: for a field quadratic in $L$, $[L_x,L_z^2]=-2iQ_{yz}$, such that the orbital dipole precesses into a quadrupole (Supplementary Note 5). This precession is interrupted by momentum scattering. For $t_{2g}$ bands with short-range impurities, a conserving kinetic theory gives~\cite{Manchon2026}
\begin{equation}\label{eq:tauL}
\frac{1}{\tau_L} = \frac{1}{2\tau}\sum_{i}\frac{\mathcal N_i}{\mathcal N}\,\frac{\zeta_i^2}{1+\zeta_i^2}, \qquad \zeta_i = \tau/\tau_i,
\end{equation}
where $\tau$ is the momentum relaxation time, $\tau_i$ the orbital precession time in band $i$, set by its crystal-field splitting at the Fermi level, and $\mathcal N_i/\mathcal N$ the fraction of the Fermi-level density of states in that band. In clean samples, $1/\tau_L\to1/2\tau$, similarly to the Elliott--Yafet mechanism~\cite{Elliott1954,Yafet1963}; in dirty samples, frequent scattering averages out the crystal field and protects the orbital moment, $1/\tau_L\propto\tau$, which is reminiscent of the D'yakonov--Perel' motional narrowing~\cite{Dyakonov1972,Sohn2024}.

Combining Eqs.~\eqref{eq:alphatau} and \eqref{eq:tauL} leads to the central prediction of this work. In the Elliott--Yafet-like regime, $\tau_L\propto\tau$ and therefore $\alpha_\orb\propto\tau$, which corresponds to Kambersk\'y's conductivity-like damping. In the D'yakonov--Perel'-like regime, $\tau_L\propto1/\tau$ and therefore $\alpha_\orb\propto1/\tau$, which corresponds to the resistivity-like damping. This argument uses only the structure of Eq.~\eqref{eq:tauL}: the two regimes are separated by $\zeta_i\sim1$, and neither the momentum relaxation time nor the crystal-field precession time involves $\xi$. Consequently, the crossover between the two regimes should be set by the crystal field rather than by the SOI, which enters only through the prefactor $\xi^2$ of Eq.~\eqref{eq:alphatau}. We now test this prediction in a conserving model that takes no input from Eq.~\eqref{eq:tauL}.

\subsection*{A conserving test}

We consider the $t_{2g}$ model of Ref.~\cite{Manchon2026}, $H_{\mathbf k}=tk^2+r(\mathbf k\cdot\vL)^2$, where $r$ sets the crystal-field locking of orbital moment and momentum, and add an exchange term $\Delta S_z$ and SOI $\xi\vL\cdot\vS$. Short-range disorder is treated in the self-consistent Born approximation including ladder vertex corrections, which enforce the Ward identities of charge, spin and, where it is conserved, orbital angular momentum (Methods). Here, conserving refers to the disorder problem: the self-energy and the vertex follow from the same approximation, and the electron--electron interaction enters only through the exchange splitting.

\begin{figure}[t]
\centering
\includegraphics[width=\textwidth]{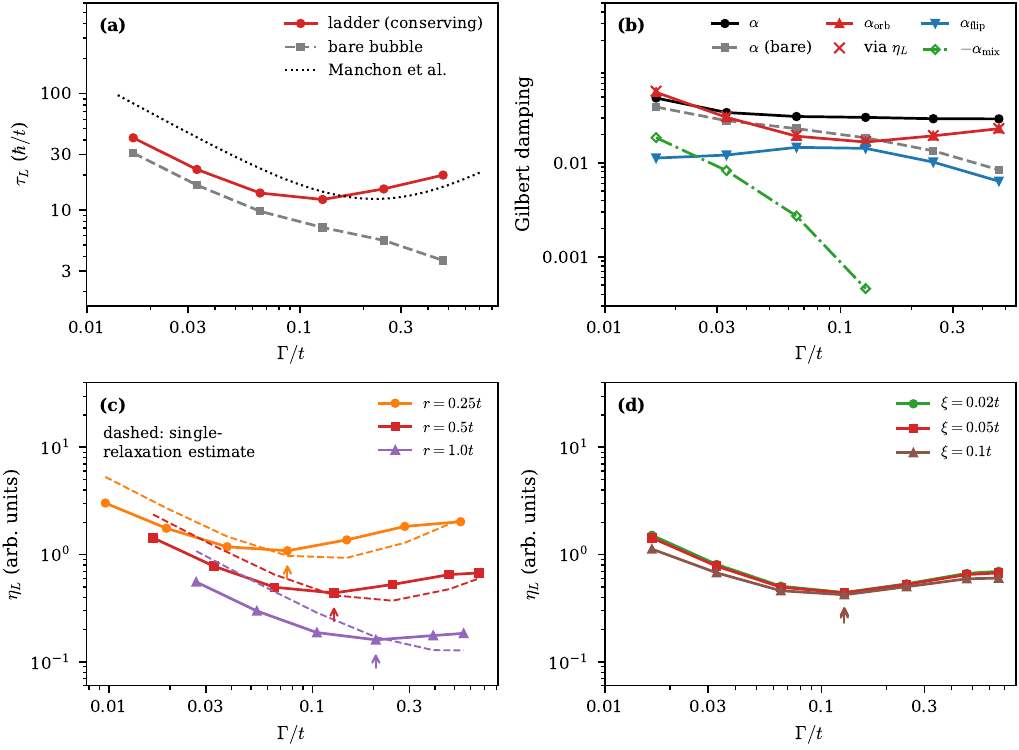}
\caption{\textbf{Damping and orbital relaxation in a conserving $t_{2g}$ model.} Results for $E_F=t$, $\Delta=0.3t$, as a function of the disorder broadening $\Gamma$; for $\Gamma\gtrsim0.5t$ the broadening approaches the interband splittings and the results are qualitative (Methods). \textbf{a} Orbital relaxation time in the paramagnetic limit ($r=0.5t$, $\Delta=\xi=0$) from the ladder (conserving) and bare-bubble calculations, compared with the analytic result of Manchon \emph{et al.}~\cite{Manchon2026}. \textbf{b} Gilbert damping and its channels for $r=0.5t$, $\xi=0.05t$; crosses show $\alpha_\orb$ evaluated from the transverse orbital damping via Eq.~\eqref{eq:alphaorb}, open diamonds the negative interference term. \textbf{c} Transverse orbital damping $\eta_L=8|\langle S_z\rangle|\alpha_\orb/\xi^2$, which does not depend on the normalization by the magnetization, for three crystal-field strengths $r$ at $\xi=0.05t$ (symbols) and the independent single-relaxation estimate $\chi^{\rm intra}_L\tau_L$ (dashed); arrows mark the minima. \textbf{d} The same for three SOI strengths at $r=0.5t$.}
\label{fig:modelB}
\end{figure}

The relevance of vertex corrections is illustrated in Fig.~\ref{fig:modelB}a. In the paramagnetic limit, the ladder calculation reproduces the non-monotonic orbital relaxation time of Ref.~\cite{Manchon2026}, with its minimum at a broadening about half that of the analytic expression, $\approx0.12t$ instead of $0.23t$ for $r=0.5t$. In contrast, the bare bubble decreases monotonically and completely misses the second regime. This failure becomes obvious in the limit $r\to0$, where $L$ is conserved: while the ladder $\tau_L$ diverges as $1/r^2$, as expected, the bare bubble predicts a finite relaxation rate for a conserved quantity. Once exchange and SOI are switched on (Fig.~\ref{fig:modelB}b), the orbital channel computed directly from the torque correlator agrees within a few per cent with Eq.~\eqref{eq:alphaorb}, and, similarly to $\tau_L$, it first decreases and then increases with disorder. In contrast, the bare $\alpha$ decreases monotonically: without vertex corrections the resistivity-like branch of the damping is lost together with the D'yakonov--Perel'-like branch of orbital relaxation.

\begin{figure}[t]
\centering
\includegraphics[width=\textwidth]{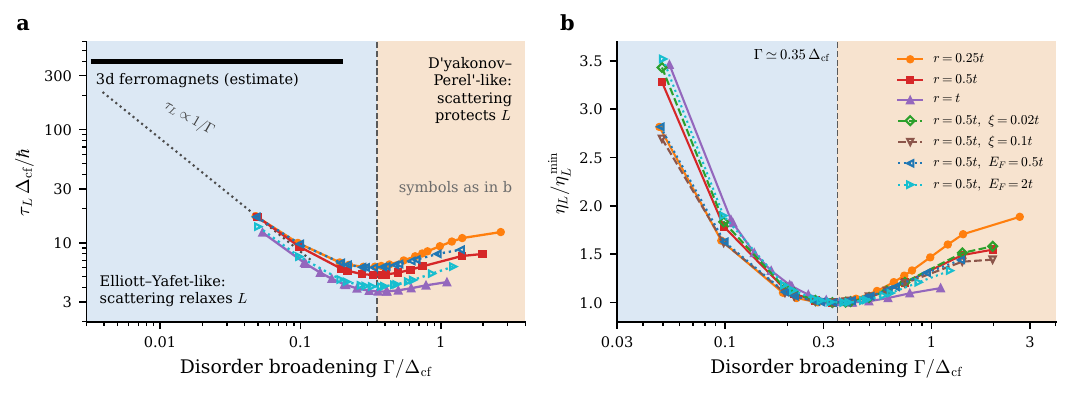}
\caption{\textbf{Regimes of orbital relaxation and of the orbital damping.} \textbf{a} Orbital relaxation time in units of $\hbar/\Delta_{\rm cf}$ versus $\Gamma/\Delta_{\rm cf}$ for three crystal fields ($\xi=0.05t$), where $\Delta_{\rm cf}=rE_F/(t+r)$ is the crystal-field splitting at the Fermi surface; open symbols, two further Fermi energies at $r=0.5t$. In the Elliott--Yafet-like regime (blue) scattering relaxes the orbital moment and $\tau_L\propto1/\Gamma$ (dotted); in the D'yakonov--Perel'-like regime (orange) scattering averages out the crystal-field torque and protects it. The bar marks the range estimated for $3d$ ferromagnets, $\Gamma$ of a few to 100~meV and $\Delta_{\rm cf}\approx0.5$--1~eV, which is not computed. \textbf{b} Transverse orbital damping $\eta_L$, normalized to its minimum, for three crystal fields, three SOI strengths and three Fermi energies: all minima lie at $\Gamma\simeq0.35\,\Delta_{\rm cf}$ (dashed; 0.31--0.40 from refined grids), independently of $\xi$.}
\label{fig:regimes}
\end{figure}

The position of the crossover provides the test. If the two regimes of the damping are indeed the two regimes of orbital relaxation, the minimum of the orbital dissipation has to move with the crystal-field locking $r$ and to remain unchanged upon modification of the SOI. To test this independently of the normalization by the magnetization, Figs.~\ref{fig:modelB}c and \ref{fig:modelB}d show the transverse orbital damping $\eta_L=8|\langle S_z\rangle|\alpha_\orb/\xi^2$ itself. As shown in Fig.~\ref{fig:modelB}c, the minimum moves with $r$ and is located at $\Gamma\approx0.06t$, $0.11t$ and $0.20t$ for $r=0.25t$, $0.5t$ and $t$, as obtained from refined disorder grids around each minimum. These values are not proportional to $r$; they follow instead the crystal-field splitting at the Fermi surface, $\Delta_{\rm cf}=rE_F/(t+r)$, with $\Gamma_{\min}/\Delta_{\rm cf}=0.31$, $0.34$ and $0.40$. Changing $\Delta_{\rm cf}$ through the Fermi energy rather than through $r$ confirms this scaling: for $r=0.5t$, the ratio is $0.33$ at $E_F=0.5t$ and $0.37$ at $E_F=2t$, such that $\Gamma_{\min}\approx0.35\,\Delta_{\rm cf}$ within about 15\% in all cases (Fig.~\ref{fig:regimes}). The order of magnitude follows from Eq.~\eqref{eq:tauL}: the crossover lies at $\zeta\sim1$, where the momentum relaxation time matches the orbital precession time $\hbar/\Delta_{\rm cf}$, i.e. at $\Gamma=\hbar/2\tau\sim\Delta_{\rm cf}/2$, and vertex corrections shift it to smaller broadening, as in the paramagnetic limit discussed above. The precise prefactor depends on the band structure, and $\Delta_{\rm cf}$ should be understood as a characteristic scale of the two Fermi-surface sheets. The second observation does not rely on this identification: the minimum does not move with $\xi$, as shown in Fig.~\ref{fig:modelB}d. At fixed $r$, the curves obtained for $\xi=0.02t$, $0.05t$ and $0.1t$ have their minimum at the same disorder strength, $\Gamma\approx0.11t$ (between $0.108t$ and $0.115t$), and collapse onto each other once divided by $\xi^2$, within 6\% for $\xi=0.02t$ and $0.05t$ and within about 20\% for $\xi=0.1t$, for which $\xi/\Delta=0.33$ lies outside the accuracy range of Eq.~\eqref{eq:alphaorb}. Thus, while the SOI sets the magnitude of the damping, the crystal field determines where its two regimes meet. Over the whole range, the intraband orbital susceptibility varies by at most 12\%, which demonstrates that the non-monotonic behaviour of the orbital dissipation originates from $\tau_L$ and not from the static response. Beyond its minimum, $\eta_L$ increases by up to factors of 1.9, 1.6 and 1.15 for $r=0.25t$, $0.5t$ and $t$ within $\Gamma\le0.7t$: the D'yakonov--Perel'-like branch is most pronounced for weak crystal fields.

The dashed lines in Fig.~\ref{fig:modelB}c provide an independent check. They correspond to the single-relaxation estimate $\eta_L\simeq\chi^{\rm intra}_L\tau_L$, built from the analytic orbital relaxation time of Ref.~\cite{Manchon2026} and from the intraband orbital susceptibility of the clean bands, without any input from the damping calculation. Nevertheless, it reproduces the magnitude of the orbital channel within a factor of two over the whole range as well as the trend of its minimum with $r$, although the estimated minima lie at two to three times the broadening of the Kubo results.

The ladder acts on all 36 operators of the spin--orbital space, such that the coupling between orbital dipoles and quadrupoles, central to the analysis of Ref.~\cite{Manchon2026}, is fully included. This allows us to test whether $\tau_L$ describes an actual dynamical mode (Methods). A single dipole mode of the ladder kernel carries the whole orbital dissipation in the paramagnetic limit, and the dipole modes of the two spin blocks carry between 87\% and 100\% of it in the magnet. At weak disorder, the lifetime of this mode coincides with $\tau_L$ within 2\%: the Elliott--Yafet-like branch is the relaxation of a single orbital dipole mode. With increasing disorder, the vertex enhancement of the same mode grows from 1.35 to 10.6, which is the microscopic form of the motional narrowing behind the D'yakonov--Perel'-like increase of $\eta_L$. In the crossover and dirty regimes, the mode lifetime is smaller than $\tau_L$ by factors of two to three, so that $\tau_L$ is there an effective low-frequency relaxation time, whereas $\eta_L$ and its non-monotonic dependence on disorder remain well defined.

Whether the total damping exhibits Kambersk\'y's minimum then depends on the competition between the channels. The spin-flip channel peaks where the orbital channel is smallest and decreases on the dirty side, while the interference term is negative in the clean limit, reaching about $-40\%$ of $\alpha$ before vanishing once the broadening exceeds the SOI splittings. For $r=0.5t$ (Fig.~\ref{fig:modelB}b), the rise of the orbital channel is compensated by the decrease of the spin-flip channel, and the total damping decreases and saturates rather than displaying a minimum. For the weaker crystal field $r=0.25t$, the orbital rise dominates and the total damping shows a clear minimum, increasing from 0.047 to 0.065 between $\Gamma\approx0.08t$ and $0.5t$. A pronounced minimum of the total damping is therefore expected in systems with weak crystal fields, a large exchange splitting and weak spin-flip scattering. In this isotropic model, interband transitions between SOI-split bands, which in real metals arise from specific band crossings~\cite{Chen2025,Chen2025vdW}, do not contribute to the resistivity-like damping.

\subsection*{Orbital-flip scatterers}

So far, the impurities were orbital-blind: they change the wave vector but not the orbital moment, which relaxes only because the crystal field ties it to the wave vector. Real scatterers are, however, often more complex. An impurity with an aspherical charge distribution scatters electrons through its electric quadrupole~\cite{Kondo1962}, an effect directly observed by Friederich and Fert as an anisotropic resistivity of rare-earth impurities in gold that vanishes for Gd and changes sign with the $4f$ quadrupole~\cite{FriederichFert1974}. We therefore add such scatterers, $V=V_0+V_2[(\hat{\mathbf n}\cdot\vL)^2-2/3]$ with random $\hat{\mathbf n}$ and $\kappa=V_2^2/V_0^2$. They directly flip the orbital moment but leave the spin unaffected, such that the Larmor protection remains intact.

\begin{figure}[t]
\centering
\includegraphics[width=0.6\textwidth]{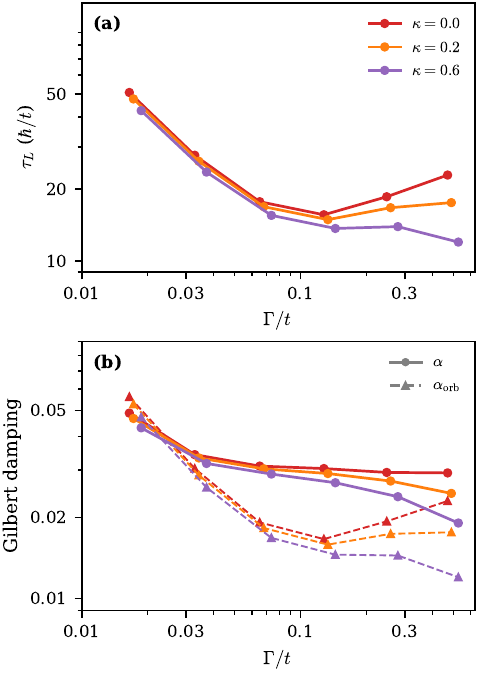}
\caption{\textbf{Orbital-flip scattering.} Model of Fig.~\ref{fig:modelB} ($r=0.5t$, $\xi=0.05t$) with scalar and quadrupolar impurities in the ratio $\kappa=V_2^2/V_0^2$. \textbf{a} Transverse orbital relaxation time $\tau_L$ in the ferromagnetic state. \textbf{b} Total damping (solid lines, circles) and orbital channel (dashed lines, triangles).}
\label{fig:quad}
\end{figure}

As shown in Fig.~\ref{fig:quad}, a small admixture is sufficient to change the picture. With a quadrupolar contribution of only about 13\% of the scalar-disorder contribution ($\kappa=0.6$), the D'yakonov--Perel'-like rise of $\tau_L$ is suppressed, because scattering no longer protects the orbital moment, and the resistivity-like branch of the damping is suppressed with it. Nevertheless, the orbital channel follows the orbital relaxation time as before, with the ratio of the orbital dissipation to $\tau_L$ unchanged within a few per cent. Thus, the nature of the scatterers affects the shape of $\alpha$ as function of disorder, but not the link between damping and orbital relaxation.

\section*{Discussion}

The clean separation between crystal-field and spin--orbit scales found in the model deserves a critical examination for real metals. In $3d$ ferromagnets, the crystal-field splittings of the $d$ bands at a generic point of the Fermi surface are of the order of 0.5--1~eV, whereas realistic broadenings range from a few to about 100~meV. Over most of the Fermi surface, Fe, Co and Ni are therefore deep in the Elliott--Yafet-like regime of orbital relaxation (Fig.~\ref{fig:regimes}), consistent with the conductivity-like damping of Fe dominated by intraband orbital excitations~\cite{Chen2025}. Read backwards, Eq.~\eqref{eq:alphatau} gives, with $\alpha\approx2\times10^{-3}$, $\xi\approx50$~meV, $|\langle S_z\rangle|\approx1.1$ and an intraband orbital susceptibility between 0.3 and 1~eV$^{-1}$ per atom, a local orbital relaxation time of roughly 5--15~fs for Fe. This is an order-of-magnitude consistency check, uncertain by at least a factor of three, but it places the atom-centred orbital moment of Fe on the femtosecond scale predicted by kinetic theory~\cite{Manchon2026}, a quantity different from the transport lifetimes extracted in light metals from Hanle and pumping experiments~\cite{Sala2023,Sun2025,Kang2026}. A D'yakonov--Perel'-like orbital contribution can only arise near band degeneracies, in analogy with the spin hot spots at which the Elliott--Yafet spin relaxation of metals is enhanced~\cite{Fedorov2008,Gradhand2009}. At these hotspots, however, the splitting is often lifted by the SOI itself, such that the crystal-field and spin--orbit scales tend to merge, in line with the observation that the damping minima of Fe and Ni occur at broadenings of the order of the SOI splittings~\cite{Gilmore2007}.

We therefore do not expect the clean crystal-field control of the crossover to be observable in bulk $3d$ ferromagnets. The mechanism should rather manifest itself in systems where the relevant orbital splittings are small and tunable, such as strained films, low-dimensional magnets with weak crystal fields, or alloys in which the orbital texture at the Fermi surface is controlled independently of the SOI. Our results point to four conditions: an orbital splitting at the Fermi surface comparable to the broadenings that disorder or temperature can reach, of the order of 0.1~eV rather than 1~eV; large orbital matrix elements at the Fermi energy, which set the weight of the orbital channel; an exchange splitting large compared with $\xi$; and weak orbital-flip and spin-flip scattering. Natural handles are strain, which tunes the crystal field and was shown to modify both the orbital moment and the damping of permalloy~\cite{Hu2024}, and isoelectronic $3d$, $4d$ and $5d$ alloys, in which the crystal field changes less than the SOI. The test then consists in following the position of the minimum against an independently determined crystal-field splitting, while monitoring the resistivity. Experiments usually vary temperature rather than disorder, and the two are not equivalent. Phonons add to the broadening, but they are not orbital-blind: by modulating the crystal field, phonon scattering can relax the orbital moment directly and act in part as orbital-flip scattering, which suppresses the D'yakonov--Perel'-like branch (Fig.~\ref{fig:quad}). The resistivity-like rise of the orbital channel is therefore more likely to appear when static disorder is increased at low temperature than upon heating, and a comparison of both routes at equal resistivity provides an additional test.

Three further tests follow from our results. First, orbital-flip scatterers suppress the resistivity-like branch, in contrast to isotropic scatterers at the same resistivity. Rare-earth impurities, whose $4f$ quadrupole scatters conduction electrons~\cite{Kondo1962,FriederichFert1974} and which strongly enhance the damping of permalloy~\cite{Woltersdorf2009,Rebei2006}, are an obvious choice; a series across the heavy rare earths could show whether the effect follows the $4f$ quadrupole, although Gd is not a clean reference since its spin moment and exchange scattering also affect the damping. The same comparison separates the two possible sources of resistivity-like damping in real metals: the D'yakonov--Perel'-like regime of orbital relaxation, which orbital-flip scattering suppresses, and interband transitions between SOI-split bands~\cite{Chen2025,Chen2025vdW}, which it does not. Second, if a mirror plane perpendicular to the magnetization makes the transverse orbital moment odd, $\chi^{\rm intra}_L$ vanishes and with it the conductivity-like branch of the orbital channel, which explains the monotonic and ultralow damping of monolayer Fe$_3$GaTe$_2$ with out-of-plane magnetization~\cite{Chen2025vdW}; tilting the magnetization should restore it. Third, combining Eqs.~\eqref{eq:dg} and \eqref{eq:alphaorb}, the ratio $\alpha_\orb/(\Delta g)^2$ does not depend on the SOI constant, which offers a possible microscopic interpretation of the linear scaling of $\alpha$ with $(g-2)^2$ observed in FeCo films~\cite{Lao2026}, where it was attributed to the interfacial SOI. Its temperature dependence should reveal the regime of orbital relaxation, and measuring the $g$-factor by ferromagnetic resonance, which contains the full orbital moment including itinerant circulation~\cite{Thonhauser2005,Lopez2012}, together with the atom-centred moment from X-ray magnetic circular dichroism separates the local and itinerant parts of the static orbital response.

Our approach has clear limits. The projection onto the spin-conserving orbital channel assumes strong exchange; as the exchange splitting decreases, the spin-flip channel grows until it matches the orbital one, and the damping turns into the spin relaxation of conduction electrons~\cite{Tserkovnyak2004,Sokolewicz2024} (Supplementary Note 9). In the opposite limit of locked orbital moments, realized in $4f$ magnets, the precessing variable is $\vJ$ itself, there is no Larmor-type protection, and the damping is set directly by the crystal-field torque, with no factor $\xi^2$ (Supplementary Note 10). The model of this work is an isotropic effective $l=1$ description, and the positions of the crossovers, and the weight of the D'yakonov--Perel'-like branch relative to interband SOI contributions in Fe, Co and Ni, are material-specific and remain to be computed. The orbital channel can, however, already be estimated from ground-state spectral functions at the Fermi level; the corresponding density-of-states expressions, and a test for magnetic adatoms, are given in Supplementary Note 6. An orbital exchange--correlation kernel, absent in standard spin-density functionals~\cite{VignaleRasolt1987,Brooks1985}, enhances the orbital channel nearly uniformly without moving its minimum (Supplementary Note 11).

More generally, our results show that the atom-centred orbital moment acts as a dynamical reservoir between the spin and the lattice: its static response sets the $g$-shift and the anisotropy, and its relaxation time sets both the damping and the inertia. The two regimes of orbital relaxation are transferred into the orbital channel of the Gilbert damping, with a crossover set by the crystal field rather than by the SOI; whether they also shape the total damping depends on the weight of the spin-flip channel. This has three consequences for the field. First, it changes the design rules for magnetic dissipation: besides the SOI and the density of states at the Fermi level, the crystal field and the orbital character of the Fermi-surface states, which strain, alloying and interfaces can tune, decide whether the orbital channel, and with it the damping wherever this channel dominates, is conductivity-like or resistivity-like, and orbital-flip scatterers offer an additional handle. Second, it connects magnetization dynamics with orbitronics: since the damping and the $g$-shift derive from the same orbital response, ferromagnetic resonance can serve as a probe of the local orbital relaxation time, whose magnitude is currently debated. Third, it provides first-principles theory with a single object, the orbital response with conserving scattering, from which the $g$-factor, the anisotropy, the damping and the inertia follow consistently. A quantitative verification from first principles, including conserving scattering in realistic multiband electronic structures, is the natural next step.

\section*{Methods}

\subsection*{Response functions}
We use linear-response theory and set $\hbar=1$. For two operators $A$ and $B$, $\chi_{AB}(\omega)=i\int_0^\infty dt\,e^{i\omega t}\langle[A(t),B]\rangle$ denotes the retarded response of $\langle A\rangle$ to a perturbation $-B\,F(t)$, normalized per magnetic atom like $\langle S_z\rangle$. The usual magnetic susceptibility corresponds to the special case of the Zeeman coupling $\mu_B\vB\cdot(\vL_\gc+2\vS)$. The absorptive part $\chi''_{AB}={\rm Im}\,\chi_{AB}$ measures the dissipated energy, and its low-frequency slope $\eta_{AB}=\lim_{\omega\to0}\chi''_{AB}(\omega)/\omega$ defines the dissipative coefficients of this work; for transverse components, $\eta_{X^+X^-}$ stands for its symmetric part, $\eta_{X_xX_x}+\eta_{X_yX_y}$. For electrons described by retarded Green functions $G_{\mathbf k}(E)$, the bubble approximation gives $\eta_{AB}=\pi^{-1}\sum_{\mathbf k}{\rm Tr}[A\,{\rm Im}G_{\mathbf k}(E_F)\,B\,{\rm Im}G_{\mathbf k}(E_F)]$; in the presence of disorder, the vertex $B$ is dressed by vertex corrections as described below. Sign conventions and the derivation of Eq.~\eqref{eq:alpha} are given in Supplementary Note 2.

\subsection*{Intraband and interband orbital response}
In the eigenbasis $|n\mathbf k\rangle$ with energies $E_{n\mathbf k}$ and occupations $f_{n\mathbf k}$, the static transverse orbital response $\chi_L(0)=\chi^{\rm intra}_L+\chi^{\rm inter}_L$ consists of
\begin{equation}\label{eq:chiparts}
\begin{aligned}
\chi^{\rm intra}_L &= \sum_{\mathbf k}\sum_{E_{n\mathbf k}=E_{m\mathbf k}}\big|\langle n\mathbf k|L^+|m\mathbf k\rangle\big|^2\left(-\frac{\partial f}{\partial E}\right)_{E_{n\mathbf k}},\\
\chi^{\rm inter}_L &= \sum_{\mathbf k}\sum_{E_{n\mathbf k}\neq E_{m\mathbf k}}\big|\langle n\mathbf k|L^+|m\mathbf k\rangle\big|^2\,\frac{f_{n\mathbf k}-f_{m\mathbf k}}{E_{m\mathbf k}-E_{n\mathbf k}}.
\end{aligned}
\end{equation}
In general, orbital relaxation is a matrix problem, with different bands and multipoles relaxing at different rates, and $\tau_L=\eta_L/\chi^{\rm intra}_L$ describes the dominant relaxation of the transverse orbital dipole. Broadened interband transitions also contribute to $\eta_L$, with a share that grows with disorder (2\% at $\Gamma\approx0.017t$ and 13\% at $0.05t$ in the bubble approximation, Supplementary Note 4), such that at strong disorder $\tau_L$ is an effective relaxation time.

\subsection*{Conserving $t_{2g}$ model}
The bulk model is $H_{\mathbf k}=tk^2+r(\mathbf k\cdot\vL)^2+\Delta S_z+\xi\vL\cdot\vS$ in the $6\times6$ spin--orbital space of an effective $l=1$ shell, with $t=1$, $E_F=1$ (and $E_F=0.5$, $2$ for the Fermi-energy scan) and $\Delta=0.3$. With $\Delta>0$ the majority spin is $S_z=-\frac12$, so that the magnetization points along $+z$; the time-reversed model gives identical damping. Impurities with potential $V_0+V_2Q(\hat{\mathbf n})$, where $Q(\hat{\mathbf n})=(\hat{\mathbf n}\cdot\vL)^2-2/3$, give in the self-consistent Born approximation $\Sigma^R=\gamma_0X+\gamma_2\langle QXQ\rangle_{\hat{\mathbf n}}$, with $X=\int_{\mathbf k}(G^R-G^A)/2$ and $\gamma_{0,2}=n_iV_{0,2}^2$; the quadrupolar part contributes a fraction $\frac29\kappa$ of the scattering rate. The broadening is $\Gamma=-{\rm Tr}\,{\rm Im}\Sigma^R/6$ and $\tau=\hbar/2\Gamma$. The real part of $\Sigma$ is not recomputed but absorbed into effective band parameters; projected onto the exchange and SOI operators, it renormalizes $\Delta$ and $\xi$ by less than about 4\% for $\Gamma\le0.13t$ and by 15\% at $\Gamma=0.47t$, consistent with the qualitative character of the results at strong disorder (Supplementary Note 7).

The dissipative coefficients are $\eta_{AB}=(2\pi)^{-1}[{\rm Re}\int_{\mathbf k}{\rm Tr}(AG^R\tilde BG^A)-{\rm Re}\int_{\mathbf k}{\rm Tr}(AG^RBG^R)]$, with the vertex dressed by ladder diagrams, $\tilde B=B+\gamma_0\int_{\mathbf k}G^R\tilde BG^A+\gamma_2\langle Q[\int_{\mathbf k}G^R\tilde BG^A]Q\rangle_{\hat{\mathbf n}}$, solved as a $36\times36$ linear system; the bare bubble uses $B$. The ladder satisfies the Ward identities of the model, with relative residuals below $2\times10^{-8}$ for charge, $S_z$ (at $\xi=0$) and $L_z$ (at $r=\xi=0$), and below $2\times10^{-11}$ for the charge vertex $\Sigma^R-\Sigma^A$ with SOI and with quadrupolar scatterers. The three damping channels add up to the total damping to within $10^{-17}$. The magnetization is evaluated with the same matrix self-energy as the Green functions; compared with a scalar broadening, $|\langle S_z\rangle|$ differs by 8\% at $\Gamma\approx0.13t$ and about 25\% at $\Gamma\approx0.5t$, which affects neither the position of the minima nor the channel decomposition, and motivates showing $\eta_L$ in Figs.~\ref{fig:modelB}c,d. Minima are located by parabolic fits on refined disorder grids (Supplementary Note 7). Integrals use $1000\times16\times8$ points in $(k,\cos\theta,\phi)$ up to $k_{\max}=2.2$; $\alpha$ and $\alpha_\orb$ are converged to better than $10^{-4}$ and $\tau_L$ to about 1\% (Supplementary Note 7).

\subsection*{Eigenmodes of the ladder kernel}
The ladder vertex obeys $\tilde L=L+\mathcal K[\tilde L]$ with a $36\times36$ kernel $\mathcal K$. With its right and left eigenvectors $v_i$, $u_i$ and eigenvalues $\lambda_i$, $\tilde L=\sum_iv_i\,(u_i\cdot L)/(1-\lambda_i)$, so that each mode contributes additively to the retarded--advanced part of $\eta_L$ and vertex corrections extend its lifetime from $\tau$ to $\tau/(1-\lambda_i)$; a conserved operator has $\lambda=1$. The mode shares and lifetimes are tabulated in Supplementary Note 8.

\subsection*{Single-relaxation estimate}
The dashed lines in Fig.~\ref{fig:modelB}c use the analytic $\tau_L$ of Eq.~\eqref{eq:tauL}~\cite{Manchon2026}, evaluated at the Fermi energy of each spin band, and the intraband orbital susceptibility of the clean bands. The remaining factor of up to two reflects the differences between that analytic theory, which describes the decay of an injected density in a paramagnet, and our first-moment relaxation time in the spin-split magnet.


\section*{Data availability}
The data that support the findings of this study are included in the article.

\section*{Code availability}
The codes used to generate the numerical results are provided by the author after reasonable request.


\section*{Acknowledgements}
The author thanks Xiaobai Ning, Zhe Yuan and Mathias Klaüi for fruitfull discussions. This work was supported by the Deutsche Forschungsgemeinschaft (DFG) through Project No.~328545488 -- CRC/TRR 227, Project No.~B12, and by the German Excellence Strategy -- EXC 3112/1 -- 533767171 (Center for Chiral Electronics).

\section*{Author contributions}
S.L. conceived the study, developed the theory, performed and verified the calculations, and wrote the manuscript.

\section*{Competing interests}
The author declares no competing interests.

\end{document}